\documentclass[aps,prd,onecolumn,nofootinbib,superscriptaddress]{revtex4}
\pdfoutput=1
\usepackage{graphicx}
\usepackage{amsmath}
\usepackage{amsfonts}
\usepackage{amssymb,ulem}
\usepackage{color}%
\usepackage{dcolumn}

\usepackage{MnSymbol,wasysym}
\usepackage{braket}
\usepackage{eurosym}
\usepackage{calrsfs}
\usepackage{multirow}
\usepackage{float}
\usepackage[usenames,dvipsnames,svgnames]{xcolor}

\newcommand{\RNum}[1]{\uppercase\expandafter{\romannumeral #1\relax}}
\usepackage[colorlinks=true,linkcolor=blue,urlcolor=blue,filecolor=black,citecolor=red,pdfstartview=FitV,pdftitle={},pdfsubject={},pdfkeywords={},pdfpagemode=None,bookmarksopen=true]{hyperref}
\usepackage[title]{appendix}
\makeatletter
\newcommand*{\rom}[1]{\expandafter\@slowromancap\romannumeral #1@}
\makeatother

\newcommand{\dd}{\mathrm{d}}
\newcommand{\ii}{\mathrm{i}}

\newcommand{\cC}{\mathcal{C}}

\begin{document}
\baselineskip=0.5 cm

\title{Near-critical Entanglement Response of Magnetically Localized Holographic Condensates}


\author{George Koutsoumbas}
	\email{kutsubas@central.ntua.gr}
	\affiliation{Physics Division, School of Applied Mathematical and Physical Sciences, National Technical University of Athens, 15780 Zografou Campus,
    Athens, Greece.}

\author{Xiao-Mei Kuang}
\email{xmeikuang@yzu.edu.cn}
\affiliation{Center for Gravitation and Cosmology, College of Physical Science and Technology, Yangzhou University, Yangzhou, 225009, China.}

\author{Eleftherios Papantonopoulos}
 \email{lpapa@central.ntua.gr}
\affiliation{Physics Division, School of Applied Mathematical and Physical Sciences, National Technical University of Athens, 15780 Zografou Campus,
    Athens, Greece.}

\author{ Alexandros Siderakis}
	\email{alexandrosside@gmail.com}
	\affiliation{Physics Division, School of Applied Mathematical and Physical Sciences, National Technical University of Athens, 15780 Zografou Campus,
    Athens, Greece.}

\begin{abstract}
\baselineskip=0.4 cm
We study the near-critical entanglement response of magnetically localized condensates in an Einstein--Maxwell--scalar model with a higher scalar--electromagnetic derivative coupling. The scalar onset problem determines the condensation threshold and spatial profile. The magnetic field lowers the critical temperature and sets the transverse localization scale of the lowest Landau level, whereas the derivative coupling modifies the radial profile and has a field-dependent effect on the onset. Working to second order in the
condensate amplitude, we obtain the leading correction on the holographic entanglement entropy from the metric
perturbation on the normal-state extremal surface. For the parameter sets studied, the entanglement entropy is lower than in the normal state at matched temperature and boundary sources.
\end{abstract}

\maketitle
\tableofcontents

\newpage
\section{Introduction}
\label{sec:intro}

A powerful tool in describing strongly coupled processes in quantum field theories in which the perturbation theory breaks down is the AdS/CFT correspondence. Using the holographic principle, the strongly coupled processes are mapped to processes in gravitational theories where the coupling is weak \cite{Maldacena:1997re,Gubser:1998bc,Witten:1998qj}.  This duality process has been applied to different theories of  theoretical physics, including areas of condensed matter physics like superconductivity \cite{Horowitz:2010gk}  and superfluity \cite{Hartnoll:2009sz}. According to the holographic principle the gravitational dual of the various processes has to be specified. Therefore, a gravitational process will be dual to the dynamical passage of a
system from a pure state in its low-temperature phase to an  thermalized state in its high temperature phase. This gravitational dual process will result in black hole formation via gravitational collapse of a scalar field in AdS space
\cite{danielsson,janik1,chesler,garfinkle,Garfinkle:2011tc}, or  of a collapsing  thin shell of matter described by an AdS-Vaidya metric
\cite{bhattacharya,lin,Balasubramanian:2010ce,Balasubramanian:2011ur}.

The holographic superconductor is one of the first system  in  condensed matter that this duality principle was applied  \cite{Hartnoll:2009sz}. In this system gravity is described by an Einstein-Maxwell-scalar field theory with a negative cosmological constant \cite{Hartnoll:2008vx,Hartnoll:2008kx} while the dual boundary field theory  is described by a theory  in which the scalar field corresponds to an operator, the
order parameter. According to the  holographic duality,  the gravity sector below a certain critical temperature the black hole acquires scalar hair,  while in the boundary  the scalar field  condenses below the critical temperature \cite{Gubser:2008px}. 

In the gauge/gravity duality processes, the temperature is very important and the understanding of its  low temperature limit is crucial.  In the gravity sector we have to go beyond the probe limit in the sense that we have to consider  fully back-reacted gravitational systems, while in  the boundary theory to go to zero temperature  leads to strongly coupled systems in the quantum physics and new  superfluid phenomena arise \cite{Alsup:2012ap, Alsup:2012kr}. The entanglement entropy can probe this low temperature regime \cite{Ryu:2006bv,Ryu:2006ef} as it was proposed in \cite{Albash:2012pd}. The entanglement entropy measures how a given quantum system is strongly correlated (entangled).  As the temperature goes to zero the entanglement entropy describes and categorizes  different phases and their corresponding phase transitions of a quantum system. The entanglement entropy is directly related to the degrees of freedom of the system under consideration and it is non-vanishing at zero temperature so we can use it as an order  parameter of quantum phase transition at zero temperature. 

The entanglement entropy $S_A$ can be described as follows \cite{Nishioka:2009un}. Consider a system $A$ in a $(d+1)$-dimensional Quantum Field Theory  and a $d$-dimensional space-like subsystem $B$ which is a complement of $A$.
 Then, the  entanglement entropy $S_A$ is the  entropy of the reduced density matrix when we  smear out degrees of freedom inside the subsystem $B$. To have a better understanding  consider a system $A$ consisting of spins  which are oriented in a such a way as to form Cooper pairs. Then apply an external magnetic field and step by step increase its strength. Then the degeneracy of the Cooper pairs breaks down and stripes of oriented spins are formed and call these stripes  subsystem $B$. Then $S_A$ measures how the subsystems $A$ and $B$ are correlated with each other.
In our calculation $A$ is a spatial strip centered on the condensate. Tracing over its exterior gives the reduced state $\rho_A$, whose entropy is $S_A=-\operatorname{Tr}(\rho_A\log\rho_A)$. If the full system is in a pure state, this measures entanglement across the edges of the strip. At finite temperature, thermal fluctuations also contribute to $S_A$.

Various properties of holographic superconductors at low temperatures were described by entanglement entropy. The entanglement entropy across the superconducting phase transition was studied  in a gauged supergravity model \cite{Albash:2012pd} and it was found that the entanglement entropy is lower in the superconducting phase than in the normal phase. This is a result of some kind of reorganization of the degrees of freedom of the system.
In a superconducting phase  electrons are bounded to form Cooper pairs and therefore less degrees of freedom remain comparable to the normal phase. In \cite{Kuang:2014kha} the entanglement entropy was used as a probe to study  the proximity effect in a holographic superconductor. The proximity effect describes the dynamics of a system near the superconductor-normal metal interface where the superconducting electrons (Cooper pairs) may penetrate from the superconducting to normal phase.

A holographic superconductor was build in \cite{Kuang:2013oqa, Kuang:2014kha} with a dual boundary field described by a theory similar to the generalized Ginzburg-Landau theory. In this theory a  $U(1)$ gauge field was introduced in addition to a  complex scalar field which was coupled to a charged AdS black hole.  In this model there was   a higher-derivative coupling between the $U(1)$
gauge field and the scalar field with coupling constant $\eta$. This
coupling was provided by a potential term which in a covariant form has the form $V(\Psi)=m^2|\Psi|^2+\eta
|F^{\mu\nu}D_\nu\Psi|^2,\label{holpot} $  where $F=dA$ is the
strength of a U(1) gauge field $A_\mu$, $\Psi$ is a charged
complex scalar field of charge $q$ and mass $m$ and $D_\mu
=\nabla_\mu-iqA_\mu$. The behaviour of the condensation and  of the entanglement entropy was controlled by the parameter  $\eta$. 
It has been found that the entanglement entropy, calculated using a stripe
geometry, is less than the entanglement entropy of the normal phase. It was also found that a larger coupling parameter $\eta$  gives a larger entanglement entropy. This means that for a fixed temperature for a larger coupling, less Cooper pairs are available in the superconducting system.

In this work we will consider a holographic model in which the metric and the involved  fields will depend on an extra dimension $x$. The motivation for this consideration is to study how the entanglement entropy will be influenced by this spatial dependence. We find that as the strength of the magnetic field is increased the  superconducting order parameter is confined into a localized region while the effect of the scalar field is milder  changing  the peak height and the detailed
shape, but the dominant localization scale remains controlled by the magnetic field. The localized field appears as a droplet which is characterized by its small, often spherical shape due to surface tension, which was studied in holographic aspect in \cite{Albash:2009iq}.  We find that the magnitude of the entanglement entropy initially grows as the surface crosses the localized response near the droplet core and then saturates.

The work is organized as follows. In section \ref{sec:model} we present the holographic model. In section \ref{condensation} we discuss the critical point of the condensation. In section \ref{bacReac} we present the backreaction of the fields to the condensation. In section \ref{holog} we discuss the holographic entanglement entropy of the model and the last section  contributes to our conclusions.

\section{The Holographic Model }
\label{sec:model}

In this section we describe the holographic model with the metric function and the fields to depend on an extra  dimension $x$.

\subsection{The action and the equations of motion}

We consider a minimal holographic superconductor model with the addition of a higher-derivative coupling
\begin{equation}
S = \int d^4 x \, \sqrt{-g} \left[ 
\frac{R + 6/L^2}{16\pi G} 
- \frac{1}{4} F_{\mu\nu} F^{\mu\nu} 
- |D_\mu \Psi|^2 
- V(\Psi) 
\right]~,
\end{equation}
The potential term is given by
\begin{equation}
V(\Psi) = m^2 |\Psi|^2 + \eta |F^{\mu\nu} D_\nu \Psi|^2~,
\label{poten}
\end{equation}
where $F=dA$ is the strength of a $U(1)$ gauge field $A_{\mu}$, $\Psi$ is a complex scalar field of charge $q$ and mass $m$, and $D_{\mu}=\bigtriangledown_{\mu}-iqA_{\mu}$. 
Based on this action, we can derive the equations of motions.
Varying \(\Psi^*\) we get
\begin{equation}
 \frac{1}{\sqrt{-g}}D_\mu\!\left(
 \sqrt{-g}\,\cC^{\mu\nu}D_\nu\Psi
 \right)-m^2\Psi=0~,
\label{eq:scalar-eom}
\end{equation}
where $\mathcal C^{\mu\nu}=g^{\mu\nu}-\eta F^\mu{}_{\rho}F^{\rho\nu}$.
For completeness, the remaining equations can be written without expanding
index contractions by defining
\begin{align}
 \mathcal  Q^{\mu\nu}&=D^{(\mu}\Psi^*D^{\nu)}\Psi,\\
 \mathcal P^{\mu\nu}
 &=F^{\mu\nu}-2\eta\left(
  \mathcal Q^{\mu\rho}F^\nu{}_{\rho}- \mathcal Q^{\nu\rho}F^\mu{}_{\rho}
 \right),\label{eq:constitutive-tensor}\\
 \mathcal J^\nu
 &=\ii q\left[
 \Psi^*\cC^{\nu\mu}D_\mu\Psi
 -\Psi\cC^{\nu\mu}(D_\mu\Psi)^*
 \right].\label{eq:charged-current}
\end{align}
Then, the Maxwell equation is
\begin{equation}
 \nabla_\mu\mathcal P^{\mu\nu}=\mathcal J^\nu .
\label{eq:maxwell-eom}
\end{equation}
The Einstein equation is
\begin{equation}
 R_{\mu\nu}-\frac{1}{2}R g_{\mu\nu}-\frac{3}{L^2}g_{\mu\nu}=8\pi G T_{\mu\nu}~,
 \qquad
 T_{\mu\nu}=-\frac{2}{\sqrt{-g}}
 \frac{\delta S_{\rm matter}}{\delta g^{\mu\nu}} ~.
\label{eq:einstein-eom}
\end{equation}
We separate the two-derivative terms,
\begin{align}
 T_{\mu\nu}={}&F_{\mu\rho}F_\nu{}^\rho
 -\frac14g_{\mu\nu}F^2
 +2D_{(\mu}\Psi^*D_{\nu)}\Psi
 -g_{\mu\nu}\left(|D\Psi|^2+m^2|\Psi|^2\right)
 +T^{(\eta)}_{\mu\nu}~,\label{eq:stress-tensor}\\
 T^{(\eta)}_{\mu\nu}={}&-\frac{2}{\sqrt{-g}}
 \frac{\delta}{\delta g^{\mu\nu}}
 \int\dd^4x\sqrt{-g}\,
 \eta F^\alpha{}_{\rho}F^{\rho\beta}
 D_\alpha\Psi^*D_\beta\Psi~ ,
\label{eq:eta-stress}
\end{align}
which fixes unambiguously every metric contribution of the
higher-derivative interaction.  In the following studies, we will set $16\pi G=1$, $q=1$ and the AdS radius $L=1$. 

\subsection{Solution ansatz of the holographic system}
\label{sec:boundary-data}

For the solution of the above system, we consider the ansatz
\begin{eqnarray}\label{eq:originalAnsatz}
 ds^2&=&g_{tt}(z,x)+g_{zz}(z,x)+g_{xx}(z,x)+g_{yy}(z,x) \nonumber\\
&=& z^{-2}\left[-h(z,x)e^{-\alpha(z,x)}dt^2+\frac{dz^2}{h(z,x)}
+e^{\beta(z,x)} dx^2+e^{-\beta(z,x)}dy^2\right],\\
\Psi&=&\Psi(z,x),\qquad A=A_t(z,x) dt+A_y(z,x)dy.
\end{eqnarray}
where the dual boundary locates at $z=0$ while the event horizon is at $z=z_h$. 
The Hawking temperature along the horizon is
\begin{equation}\label{eq:Temperature}
T = -\dfrac{e^{-\alpha(z,x)/2}\partial_zh(z,x)}{4\pi}|_{z=z_h}~,
\end{equation}
which is dual to the temperature in the boundary system.
 
To study the properties of this system,  we  expand the fields in a small parameter $\xi$
\begin{align}\label{eq:fullVari}
h(z,x)&=h_0(z)+\xi^2 h_1(z,x)+O(\xi^4),&
\alpha(z,x)&=\xi^2\alpha_1(z,x)+O(\xi^4),\nonumber\\
\beta(z,x)&=\xi^2\beta_1(z,x)+O(\xi^4),&
\Psi(z,x)&=\xi\Psi_0(z,x)+\xi^3\Psi_1(z,x)+O(\xi^5),\nonumber\\
A_t(z,x)&=A_{t0}(z)+\xi^2 A_{t1}(z,x)+O(\xi^4),&
A_y(z,x)&=A_{y0}(x)+\xi^2 A_{y1}(z,x)+O(\xi^4).
\end{align}

Thus, in the leading order with $\xi=0$, we will have $\Psi(z,x)=0$, which corresponds to the normal state of this system, described by the dyonic RN-AdS black hole 
\begin{eqnarray}\label{eq:dynocMetric1}
    ds_0^2=z^{-2}[-h_0(z)dt^2+\frac{dz^2}{h_0(z)}+dx^2+dy^2]~,
\end{eqnarray}
with
\begin{equation}\label{eq:background}
h_0(z)=1-\left(1+\frac{\mu^2+B^2}{4}\right)z^3+\frac{\mu^2+B^2}{4}z^4~,
\qquad
A_{t0}(z)=\mu(1-z)~,
\qquad
A_{y0}(x)=Bx~.
\end{equation}
and the Hawking temperature is 
\begin{equation}
T_0=\frac{1}{4\pi z_h}\left(3-\frac{\mu^2+B^2}{4} z_h\right)~.
\label{eq:temperature-step1}
\end{equation}

It is noted that the order $O(\xi)$ determines the onset point of condensation on the normal state, while the Einstein-Maxwell equations at higher order will determine the backreaction of the scalar filed condensations on the background, which we will discuss up to the order $O(\xi^2)$ in the next section.

\subsection{Boundary conditions}

Before proceeding, we have to fix the boundary conditions for both radial- and $x$-directions. 

Firstly, in the AdS boundary $z\rightarrow0$, we require the geometry to be asymptotically AdS. The asymptotic expansions are
\begin{align}
h(z,x)&=1+h^{(3)}(x)z^3+\cdots,&
\alpha(z,x)&=\alpha^{(0)}(x)+\alpha^{(3)}(x)z^3+\cdots,\nonumber\\
\beta(z,x)&=\beta^{(0)}(x)+\beta^{(3)}(x)z^3+\cdots,&
A_t(z,x)&=\mu(x)-\rho(x)z+\cdots,\nonumber\\
A_y(z,x)&=Bx+J_y(x)z+\cdots,&
\Psi(z,x)&=z^{\Delta_-}\psi_-(x)+z^{\Delta_+}\psi_+(x)+\cdots,
\end{align}
where the dimensions of the scalar field operator are \cite{Klebanov:1999tb}
\begin{equation}
\Delta_\pm=\frac{3\pm\sqrt{9+4m^2L^2}}{2}~.
\end{equation}
We shall consider the mass $m^2L^2=-2$ such that $\Delta_-=1$ and $\Delta_+=2$, respectively. In this work, we adopt the standard quantization \cite{Klebanov:1999tb}, and therefore 
\begin{equation}
\psi_-(x)=0~,
\qquad
\langle\mathcal{O}_2(x)\rangle\propto\psi_+(x)~.
\label{eq:standard-quantization-sourcefree}
\end{equation}
And the boundary conditions for the backreaction variables in \eqref{eq:fullVari} are chosen as
\begin{equation}
h_1(0,x)=\alpha_1(0,x)=\beta_1(0,x)=0~,
\qquad
A_{t1}(0,x)=A_{y1}(0,x)=0~,
\label{eq:boundary-backreaction-sourcefixed}
\end{equation}
which means that the boundary metric, the chemical-potential source, and the external magnetic-field source are not changed.

Secondly, regularity at the horizon $z=z_h=1$ requires
\begin{equation}
h(1,x)=0~,
\qquad
A_t(1,x)=0~,
\qquad
\Psi,\alpha,\beta,A_y;\text{regular at }z=1.
\label{eq:horizon-regularity-fields}
\end{equation}
At the $O(\xi^2)$ level, in order to keep the horizon position fixed at $z=1$, we should impose
\begin{equation}
h_1(1,x)=0~,
\qquad
A_{t1}(1,x)=0~.
\end{equation}
Meanwhile, the temperature must be constant along the horizon. From
\eqref{eq:Temperature},
one obtains the isothermal condition
\begin{equation}
\delta T(x)=\frac{1}{4\pi}\left[\partial_zh_1(1,x)-\frac12\alpha_1(1,x)h_0'(1)\right]=\mathrm{constant},
\label{eq:horizon-isothermal-condition}
\end{equation}
and we shall set this constant to be zero.

Finally, in the $x$ direction for a localized droplet, we take a finite computational box $x\in[-L_x,L_x]$. We choose the boundary conditions satisfying
\begin{equation}
\Psi(z,\pm L_x)=0~,
\qquad
\partial_x h_1=\partial_x\alpha_1=\partial_x\beta_1=\partial_xA_{t1}=0~,
\qquad
A_y(0,x)=Bx~.
\end{equation}
It is noted that if the $x\to -x$ symmetry is used, one may compute only the region $x\ge0$, with Neumann conditions imposed at $x=0$:
\begin{equation}
\partial_x\Psi=\partial_xh_1=\partial_x\alpha_1=\partial_x\beta_1=\partial_xA_{t1}=0~.
\end{equation}

\section{Critical point of the condensation}
\label{condensation}

In this section we will discuss the procedure for finding the critical point for the formation of the droplet condensate.

\subsection{Linearized scalar equation}

At the onset of the superconducting instability the scalar field is infinitesimal.  Therefore
the scalar equation can be linearized on the normal dyonic RN--AdS background \eqref{eq:dynocMetric1} and \eqref{eq:background} \cite{Nakano:2008xc}.
As we addressed in previous sections,  the near-boundary expansion of the scalar field is
\begin{equation}
\Psi=z\psi_-(x)+z^2\psi_+(x)+\cdots .
\end{equation}
We impose the standard quantization condition $\psi_-=0$ by writing
\begin{equation}
\Psi(z,x)=z^2\Phi(z,x)~.
\label{eq:Psi-z2Phi}
\end{equation}
Substituting this form into the linearized scalar equation gives the following
two-dimensional eigenvalue problem
\begin{align}
&a(z)\partial_z^2\Phi
+\left(\frac{4a(z)}{z}+b(z)\right)\partial_z\Phi
+\left[
\frac{2a(z)}{z^2}
+\frac{2b(z)}{z}
-\frac{m^2}{z^2h_0}
+\frac{q^2a(z)A_{t0}^2}{h_0^2}
\right]\Phi  \notag\\
&\hspace{2.5cm}
+\frac{c(z)}{h_0}
\left(
\partial_x^2\Phi-q^2B^2x^2\Phi
\right)=0~,
\label{eq:full2d-linear-scalar}
\end{align}
where
\begin{equation}
a(z)=1-\eta\mu^2z^4,\qquad
c(z)=1+\eta B^2z^4,
\label{eq:ac-coefficients}
\end{equation}
and
\begin{equation}
b(z)=
\frac{h_0'}{h_0}
-\frac{2}{z}
-\eta\mu^2z^4
\left(
\frac{h_0'}{h_0}
+\frac{2}{z}
\right).
\label{eq:b-coefficient}
\end{equation}
This is the full two-dimensional linear problem in the finite box
$x\in[-L_x,L_x]$.  We take $L_x=8$ and impose the localized droplet boundary condition
\begin{equation}
\Phi(z,\pm L_x)=0~.
\end{equation}
Here we shall  consider the lowest Landau level with a Gaussian profile in the $x$-direction as \cite{Albash:2008eh}
\begin{equation}
\Psi(z,x) \sim \psi(z)  \exp[-qBx^2/2],
\end{equation}
creating a localized field that looks like a ``droplet" which is a tiny, small drop of liquid. It is a minuscule  amount of fluid, often seen as a condensation. Droplets are typically characterized by their small, often spherical shape due to surface tension.
In the present model the transverse profile follows from the same harmonic-oscillator equation as for a charged particle in a uniform magnetic field. The Gaussian width is the magnetic length $\ell_B=|qB|^{-1/2}$. Doubling the field therefore narrows the condensate by a factor of $\sqrt{2}$ along $x$, while it remains uniform along $y$. 

\subsection{Scanning algorithm and critical temperature}

We  solve the above radial scalar equation with the aforementioned boundary conditions to find the criticality of the system. In details,  for each pair $(\eta,B)$, we treat $\mu$ as an eigenvalue parameter and search for the first normalizable zero mode of the scalar field. The smallest chemical potential  for which a regular zero mode exists is the critical point $\mu=\mu_c$. We then substitute $\mu_c$ into Eq.~\eqref{eq:temperature-step1} to obtain the critical temperature 
$T_c(\eta,B)$.
We note that only the points satisfying
\begin{equation}
1-\eta\mu_c^2z^4>0~,\qquad 0\leq z\leq1~,
\label{eq:ellipticity-bound}
\end{equation}
are retained in our numeric, because when this condition is violated, the highest
$z$-derivative coefficient in Eq.~\eqref{eq:full2d-linear-scalar} vanishes
inside the bulk or at the horizon, and the linear eigenvalue problem ceases to
be uniformly elliptic.

\begin{figure}[ht!]
\centering
\includegraphics[width=0.5\textwidth]{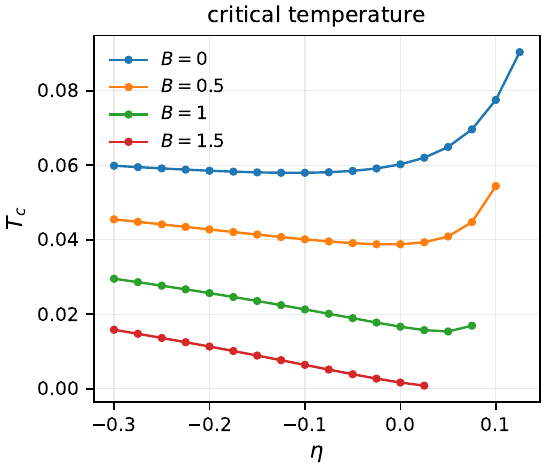}
\caption{Critical temperature $T_c$
obtained from the full two-dimensional linear eigenvalue problem.  We use a finite box $x\in[-8,8]$ with Dirichlet droplet
boundary conditions.  The four curves correspond to $B=0,0.5,1,1.5$.}
\label{fig:step1-muc-Tc}
\end{figure}

The numerical results are shown in Fig.~\ref{fig:step1-muc-Tc}.  For fixed
$\eta$, increasing the magnetic field generally lowers the critical temperature, showing that the magnetic field
suppresses the scalar instability.  The suppression is particularly strong for
$B=1.5$, where the critical temperature is already close to the near-extremal
regime around $\eta=0$.
This fall in $T_c$ has a familiar counterpart in a conventional superconductor. An applied field acts on the orbital motion of the electrons and makes it harder to sustain a coherent paired state. Here the field couples to the charged scalar, and the lower onset temperature tells us how much further the system must be cooled before the droplet can form.

The higher-derivative coupling has the opposite tendency in the reliable
positive-$\eta$ region.  For $B=0$ and $B=0.5$, positive $\eta$ reduces
$\mu_c$ and enhances $T_c$, indicating that the derivative coupling makes the
scalar mode easier to condense.  However, the available positive-$\eta$ interval
shrinks as $B$ increases because the ellipticity condition
\eqref{eq:ellipticity-bound} becomes more restrictive.  In the plots used for
the following sections we therefore stay in the conservative parameter region,
with $\eta=0.025$ as the representative positive coupling.

\section{Condensate and backreacted fields}
\label{bacReac}

In this section we will study the effects of scalar and magnetic fields on the formation of the condensate. The boundary condensate is identified using the standard holographic dictionary \cite{Skenderis:2002wp}.

\subsection{Condensate profile}

The previous calculation determines the onset mode of the superconducting
instability.  In the perturbative construction we use this two-dimensional mode
as the leading scalar profile,
\begin{equation}
\Psi(z,x)=\xi\Psi_0(z,x)+O(\xi^3)~.
\end{equation}
To display profiles away from the critical point, we use the standard
mean-field normalization
\begin{equation}
\xi=\sqrt{1-\frac{T}{T_c}}~.
\label{eq:xi-meanfield}
\end{equation}
In this section, we set $T/T_c=0.35$.
This can be understood as a perturbative extrapolation of the near critical
solution.  A fully nonlinear low-temperature solution would require solving the
complete coupled Einstein--Maxwell--scalar system.  In the present work we keep
the $O(\xi^2)$ perturbative backreaction framework and use
Eq.~\eqref{eq:xi-meanfield} to compare different profiles at the same reduced
temperature.

The scalar mode is normalized by its maximum value before multiplication by $\xi$.  The boundary condensate is extracted from the near-boundary behavior $
\Psi(z,x)=z^2\psi_+(x)+\cdots$, with 
$\langle \mathcal{O}_2(x)\rangle\propto \psi_+(x)$.
\begin{figure}[t]
\centering
\includegraphics[width=0.96\textwidth]{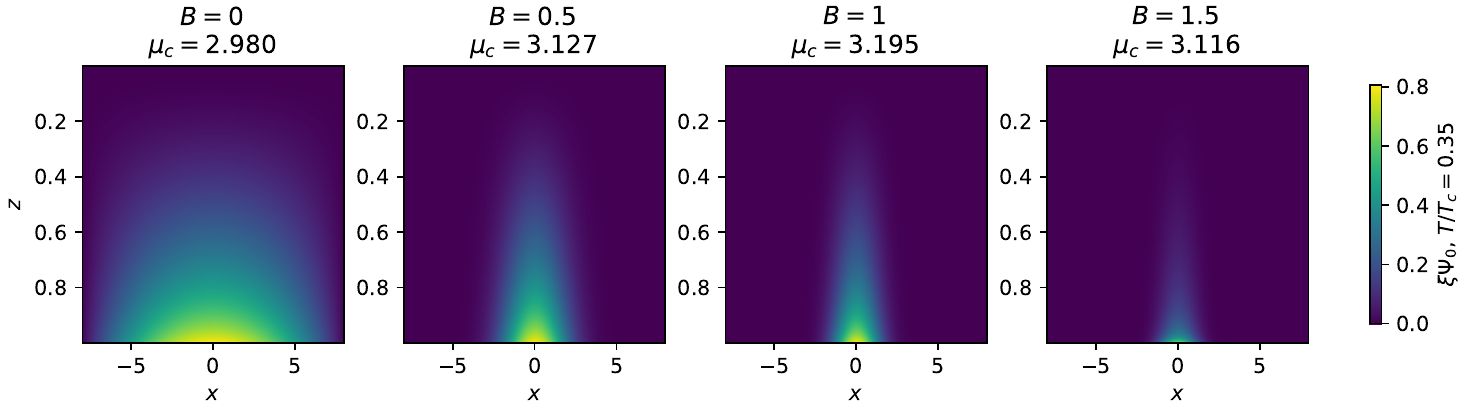}
\caption{Condensate profiles $\xi\Psi_0(z,x)$ at $T/T_c=0.35$ for fixed
$\eta=0.025$ and $B=0,0.5,1,1.5$.  The scalar field satisfies the source-free
condition at the AdS boundary, regularity at the horizon, and the localized
droplet boundary condition in the $x$ direction.  Increasing $B$ compresses the
condensate toward $x=0$, producing a narrower superconducting droplet.}
\label{fig:step2-Bscan}
\end{figure}
\begin{figure}[t]
\centering
\includegraphics[width=0.96\textwidth]{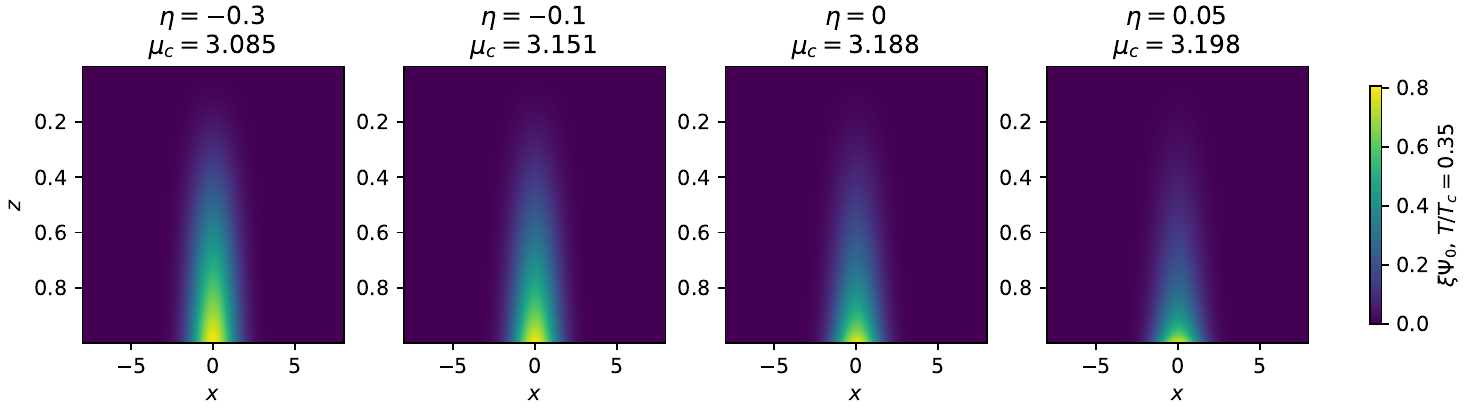}
\caption{Condensate profiles $\xi\Psi_0(z,x)$ at $T/T_c=0.35$ for fixed
$B=1$ and $\eta=-0.3,-0.1,0,0.05$.  The transverse localization is mainly
controlled by the magnetic field, while the higher-derivative coupling modifies
the radial distribution and the critical chemical potential.}
\label{fig:step2-etascan}
\end{figure}
Figs.~\ref{fig:step2-Bscan} and \ref{fig:step2-etascan} show the scalar
profiles obtained from the full two-dimensional onset mode.  At fixed $\eta$,
the magnetic field controls the transverse width of the droplet.  This behavior
comes from the effective harmonic potential $q^2B^2x^2$ in the scalar equation:
as $B$ increases, the scalar field is increasingly suppressed away from the
center and becomes concentrated near $x=0$.

At fixed $B$, changing $\eta$ in the conservative range modifies the radial
profile and the value of $\mu_c$, but it does not change the qualitative
magnetic localization.  Thus, in the present parameter region, the droplet width
is primarily set by the magnetic field, whereas the higher-derivative coupling
changes the ease of condensation and the detailed bulk distribution.

\begin{figure}[t]
\centering
\includegraphics[width=0.5\textwidth]{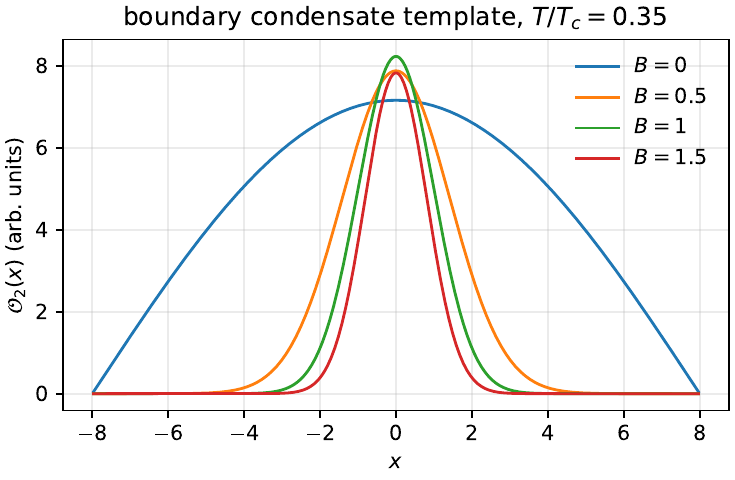}
\caption{Boundary condensate profiles $\langle \mathcal{O}_2(x)\rangle$ at
$T/T_c=0.35$ for fixed $\eta=0.025$ and different magnetic fields.  The peak
becomes sharper and the condensate width decreases as the magnetic field grows.}
\label{fig:boundary-Bscan}
\end{figure}

\begin{figure}[t]
\centering
\includegraphics[width=0.5\textwidth]{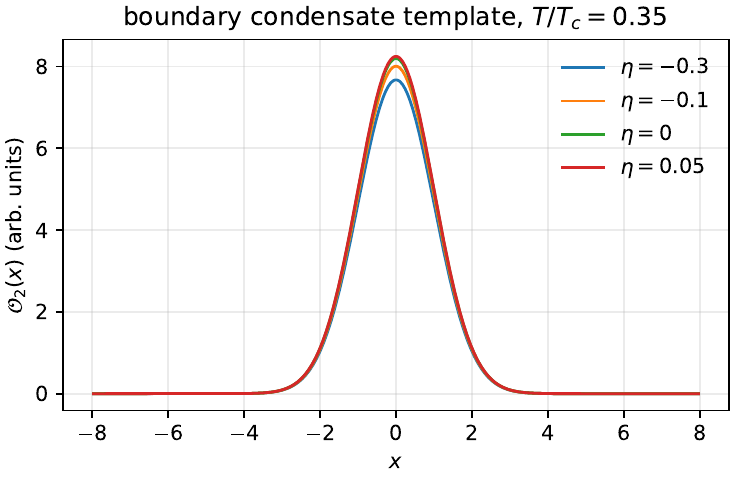}
\caption{Boundary condensate profiles $\langle \mathcal{O}_2(x)\rangle$ at
$T/T_c=0.35$ for fixed $B=1$ and different higher-derivative couplings.  The
magnetic field fixes the main droplet width, while $\eta$ changes the peak
amplitude and the detailed profile near the center.}
\label{fig:boundary-etascan}
\end{figure}

The boundary condensate profiles in Figs.~\ref{fig:boundary-Bscan} and
\ref{fig:boundary-etascan} provide a direct field-theory interpretation of the
bulk droplets.  For increasing $B$, $\langle \mathcal{O}_2(x)\rangle$ becomes more sharply
peaked around the center.  This indicates that the magnetic field confines the superconducting order parameter into a localized region.  The effect of $\eta$ is milder in the allowed range, and it changes the peak height and the detailed shape, but the dominant localization scale remains controlled by $B$.
The $B=1$ and $B=0.5$ peaks illustrate why width and height carry different information. Their central values are similar even though the $B=1$ profile is narrower. Each bulk mode was normalized to the same maximum and plotted at the same fraction of its own $T_c$, so a tall peak is compatible with a lower onset temperature. At fixed $B=1$, increasing $\eta$ from $-0.30$ to $0.05$ lowers $T_c$ to nearly half its value (Table~\ref{tab:onset-B1}). The corresponding condensate profiles in Fig.~\ref{fig:boundary-etascan} have nearly the same transverse width.

\subsection{Perturbative backreaction system}

We now compute the backreaction induced by the condensate within the
$O(\xi^2)$ perturbative framework.  To this end, we substitute
\begin{align} \label{eq-backreacted solution}
h &= h_0+\xi^2h_1+O(\xi^4)~,&
\alpha &= \xi^2\alpha_1+O(\xi^4)~,&
\beta &= \xi^2\beta_1+O(\xi^4)~, \notag\\
A_t &= A_{t0}+\xi^2A_{t1}+O(\xi^4)~,&
A_y &= A_{y0}+\xi^2A_{y1}+O(\xi^4)~,&
\Psi &= \xi\Psi_0+O(\xi^3)~,
\end{align}
into the Einstein--Maxwell equations and retaining terms of order $\xi^2$ into a linear sourced system
\begin{equation}
\mathbb{L}_{\eta,B,\mu}\bm{U}(z,x) U
=
\bm{S}\left[\Psi_0,\partial_z\Psi_0,\partial_x\Psi_0\right]~,
\qquad
\bm{U}=(h_1,\alpha_1,\beta_1,A_{t1},A_{y1})^T~ .
\label{eq:step3-linear-system}
\end{equation}
The source $\bm S$ is quadratic in the scalar zero mode and its derivatives.
The higher-derivative coupling contributes both to the scalar stress tensor and
to the Maxwell sources.  Therefore, all $\eta$-dependent terms are retained when
constructing the source and the linear operator.

\begin{figure}[t]
\centering
\includegraphics[width=0.96\textwidth]{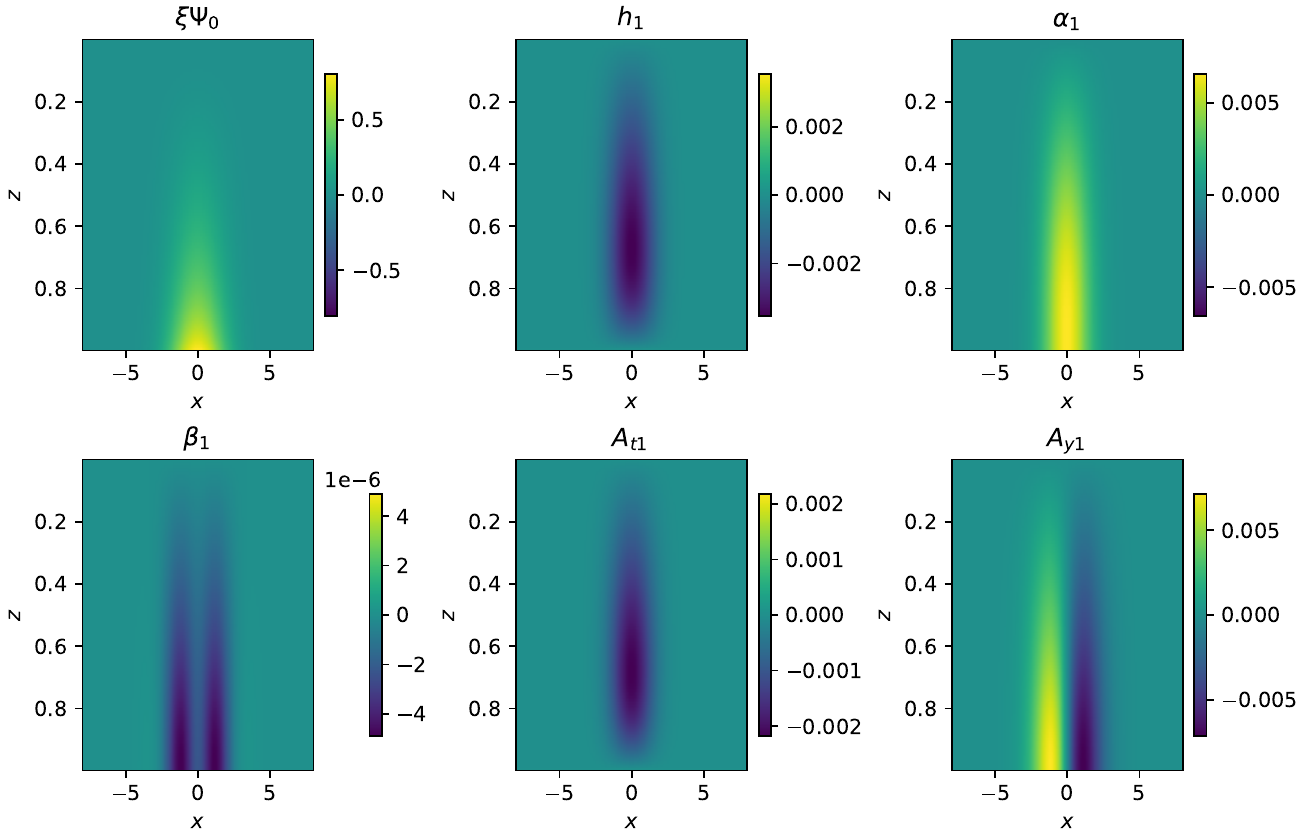}
\caption{Perturbative backreacted fields at $O(\xi^2)$ for
$\eta=0.025$, $B=0.5$, and $T/T_c=0.35$.  The six panels show
$\xi\Psi_0$, $h_1$, $\alpha_1$, $\beta_1$, $A_{t1}$, and $A_{y1}$.  The
condensate acts as a localized source for the metric and gauge-field
perturbations.  The response fields are concentrated in the droplet region,
while $A_{y1}$ exhibits an antisymmetric transverse pattern induced by the
background magnetic field.}
\label{fig:step3-backreaction-fields}
\end{figure}

\begin{figure}[t]
\centering
\includegraphics[width=0.86\textwidth]{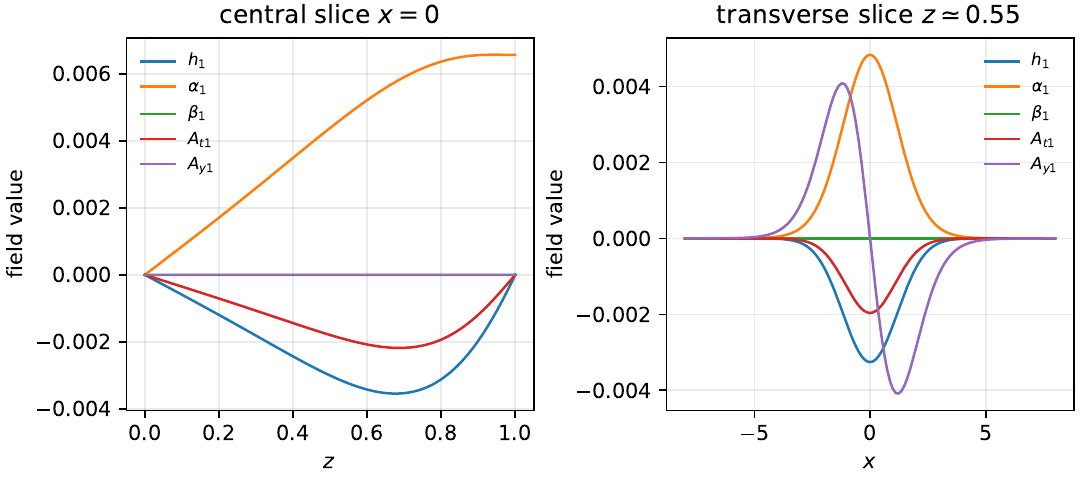}
\caption{Representative slices of the perturbative backreaction fields for
$\eta=0.025$, $B=0.5$, and $T/T_c=0.35$.  The profiles along the center of the
droplet and along representative transverse slices show that the gravitational
and electromagnetic responses are localized around the scalar condensate.}
\label{fig:step3-backreaction-slices}
\end{figure}

In practical computations, the component equations are organized as residuals
\begin{align}
\mathcal R_1&=
\left[
\frac{\mathcal E_{tt}}{g_{tt}}
-
\frac{\mathcal E_{zz}}{g_{zz}}
\right]_{O(\xi^2)}=0,\qquad
\mathcal R_2=
\left[
\frac{\mathcal E_{xx}}{g_{xx}}
-
\frac{\mathcal E_{yy}}{g_{yy}}
\right]_{O(\xi^2)}=0~,\notag\\
\mathcal R_3&=
\left[
\frac{\mathcal E_{tt}}{g_{tt}}
+
\frac{\mathcal E_{zz}}{g_{zz}}
+
\frac{\mathcal E_{xx}}{g_{xx}}
+
\frac{\mathcal E_{yy}}{g_{yy}}
\right]_{O(\xi^2)}=0~,\notag\\
\mathcal R_4&=
\left[\mathcal M^t\right]_{O(\xi^2)}=0~,\qquad
\mathcal R_5=
\left[\mathcal M^y\right]_{O(\xi^2)}=0~.
\label{eq:step3-residuals}
\end{align}
Here $\mathcal E_{\mu\nu}=0$ denotes the Einstein equations and
$\mathcal M^\nu=0$ are the Maxwell equations.  The remaining mixed Einstein equation and the $z,x$ Maxwell equations are used as numerical constraints.
The system can then be written in the finite-difference form
\begin{equation}
\mathcal R_A=
\sum_{a=1}^{5}
\left[
P^{zz}_{Aa}\partial_z^2U_a+
P^{xx}_{Aa}\partial_x^2U_a+
P^{zx}_{Aa}\partial_z\partial_xU_a+
P^{z}_{Aa}\partial_zU_a+
P^{x}_{Aa}\partial_xU_a+
P^{0}_{Aa}U_a
\right]-S_A=0~,
\label{eq:step3-coded-form}
\end{equation}
where $A,a=1,\ldots,5$~.  This form is used for the sparse matrix
implementation.

Because the numerical profiles below are shown at $T/T_c=0.35$, they should be viewed as perturbatively extrapolated $O(\xi^2)$ backreacted configurations rather than fully nonlinear low-temperature solutions.  This choice is useful for visualizing the spatial structure of the backreaction produced by the inhomogeneous condensate.

In addition, the constant-temperature condition at the horizon is monitored by
\begin{equation}
\delta T(x)=\frac{1}{4\pi}
\left[
\partial_z h_1(1,x)
-\frac12 h_0'(1)\alpha_1(1,x)
\right]~.
\label{eq:deltaT-monitor}
\end{equation}

The backreacted fields are shown in
Figs.~\ref{fig:step3-backreaction-fields} and
\ref{fig:step3-backreaction-slices}.  The functions $h_1$, $\alpha_1$, and
$A_{t1}$ are localized in the same region where the scalar condensate is largest,
as expected from their scalar energy-density and charge-density sources.  The
anisotropic metric correction $\beta_1$ is much smaller than the isotropic
corrections for this representative choice of parameters, indicating that the
geometry remains only weakly anisotropic at this perturbative order.

The gauge-field correction $A_{y1}$ shows an antisymmetric structure in the
$x$ direction.  This feature follows from the background magnetic potential
$A_{y0}=Bx$ and the inhomogeneous scalar droplet.  Overall, the perturbative
backreaction follows the spatial structure of the condensate. The gravitational
and electromagnetic responses remain localized, and their amplitudes are
consistent with the expected $O(\xi^2)$ scaling.

\section{Holographic entanglement entropy}
\label{holog}
The AdS/CFT correspondence relates the entanglement entropy of a boundary region to the geometry of its bulk dual. For a spatial region $A$ in a (d+1)-dimensional CFT with an asymptotically $\mathrm{AdS}_{d+2}$ gravity dual, the leading classical entropy is
\begin{equation}
S_A=\frac{\operatorname{Area}(\gamma_A)}{4G_N}.
\end{equation}
Here, $\gamma_A$ is the (d)-dimensional bulk extremal surface selected by the Hubeny–Rangamani–Takayanagi prescription \cite{Hubeny:2007xt}, anchored on $\partial A$ and homologous to $A$, and $G_N$ is the Newton constant in (d+2) dimensions. In a static geometry, this reduces to the Ryu–Takayanagi prescription  \cite{Ryu:2006bv}, for which $\gamma_A$ is the surface of least area on a constant-time slice. We use this geometric framework below to evaluate the holographic entanglement entropy  in the present model.
We consider the boundary strip at fixed time,
\begin{equation}
 \mathcal A:~~-\frac{\ell}{2}\leq x\leq\frac{\ell}{2}~,
 \qquad -\frac{L_y}{2}\leq y\leq\frac{L_y}{2}~.
 \label{eq:hee-strip}
\end{equation}
In the normal dyonic RN--AdS geometry, a surface $z=z_0(x)$ has
\begin{equation}
 \frac{\mathcal A_0}{L_y}=\int\!\mathrm dx\,\mathcal L_0~,
 \qquad
 \mathcal L_0=\frac{1}{z_0^2}
 \sqrt{1+\frac{z_0'^2}{h_0(z_0)}}~.
 \label{eq:hee-normal-area}
\end{equation}
Writing $z_*$ for its turning point gives the first integral
\begin{align}
 z_0'^2&=h_0(z_0)\left(\frac{z_*^4}{z_0^4}-1\right)~,
 &
 \frac{\ell}{2}&=\int_0^{z_*}\frac{\mathrm dz}
 {\sqrt{h_0(z)}\sqrt{z_*^4/z^4-1}}~.
 \label{eq:hee-first-integral}
\end{align}

At order $\xi^2$ the change of the extremal-surface embedding does not contribute because its coefficient is the Euler--Lagrange equation of
\eqref{eq:hee-normal-area}, while the boundary term vanishes because the strip
endpoints are fixed \cite{Mosk:2017vsz}.  The complete leading result is therefore obtained by
evaluating the metric perturbation on $z_0(x)$.  For the regular numerical
gauge
\begin{multline}
 \mathrm ds^2\big|_{t=\mathrm{const.}}=\frac{1}{z^2}\bigg[
 \frac{1+\xi^2q_{zz}}{h_0}\,\mathrm dz^2
 +(1+\xi^2q_{xx})\,\mathrm dx^2
 +(1+\xi^2q_{yy})\,\mathrm dy^2
 -2\xi^2q_{zx}\,\mathrm dz\,\mathrm dx\bigg]
 +O(\xi^4)~,
 \label{eq:hee-numerical-gauge}
\end{multline}
one obtains
\begin{equation}
 \mathcal S_2(\ell)\equiv
 \frac{4G_N}{L_y}\frac{S_A^{\mathrm{hairy}}-S_A^{\mathrm{normal}}}{\xi^2}
 =\int_{-\ell/2}^{\ell/2}\!\mathrm dx\,
 \frac{\mathcal L_0}{2}\left[
 q_{yy}+\frac{q_{xx}+q_{zz}z_0'^2/h_0-2q_{zx}z_0'}
 {1+z_0'^2/h_0}\right]_{z=z_0(x)} .
 \label{eq:hee-S2}
\end{equation}
This is equivalent to expanding the diagonal ansatz \eqref{eq:originalAnsatz}.  Indeed,
$q_{xx}=\beta_1$, $q_{yy}=-\beta_1$, $q_{zz}=-h_1/h_0$ and $q_{zx}=0$ in
that gauge, and hence
\begin{equation}
 \mathcal S_2^{\mathrm{diag}}(\ell)=
 -\frac12\int_{-\ell/2}^{\ell/2}\!\mathrm dx\,\mathcal L_0
 \frac{z_0'^2/h_0}{1+z_0'^2/h_0}
 \left(\beta_1+\frac{h_1}{h_0}\right)_{z=z_0(x)} .
 \label{eq:hee-S2-diagonal}
\end{equation}
The subtraction is made at identical $(\mu_c,B)$ and with the same UV cutoff. Using the mean-field normalization \eqref{eq:xi-meanfield}, the plotted finite entropy density is
\begin{equation}
 \frac{4G_N}{L_y}\Delta S_A
 =\left(1-\frac{T}{T_c}\right)\mathcal S_2
 +O\!\left((1-T/T_c)^2\right).
\label{eq:hee-temperature-map}
\end{equation}
Here $\Delta S_A=S_A^{\mathrm{hairy}}-S_A^{\mathrm{normal}}$ compares the same strip with and without the condensate. The common short-distance contribution cancels in the subtraction. Just below $T_c$, the metric responds to the square of the condensate amplitude, so the leading entropy difference is proportional to $1-T/T_c$.

\begin{figure}[tbp]
\centering\includegraphics[width=.48\linewidth]{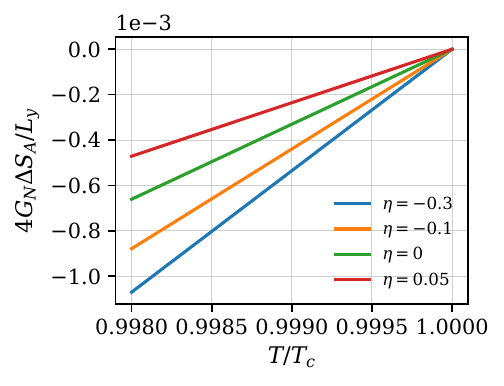}\hfill\includegraphics[width=.48\linewidth]{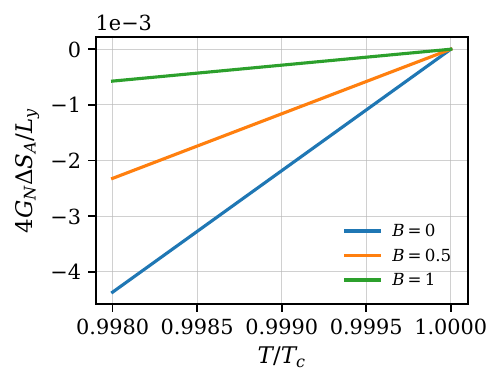}
\caption{Leading near-critical entanglement entropy differences at $\ell=3$. Left: we fix $B=1$ and $\eta=-0.3,-0.1,0,0.05$, respectively. Right: we fix $\eta=0.025$ and $B=0,0.5,1$, respectively. Note that the nearly extremal $B=1.5$ response is omitted because its background is not globally converged.}\label{fig:hee-temperature}
\end{figure}

The left plot of Fig.~\ref{fig:hee-temperature} shows the result at $B=1$ and $\ell=3$
for the four couplings specified in the draft.  The corresponding onset data
and second-order entropy coefficients are listed in Table~\ref{tab:onset-B1}.

\begin{table}[htbp]
\centering
\caption{Onset data for four values of $\eta$ at fixed $B=1$. The turning point $z_*$ and the entropy coefficient $\mathcal S_2(3)$ correspond to a strip of width $\ell=3$.}
\label{tab:onset-B1}
\begin{tabular}{@{}rrrrr@{}}
$\eta$ & $\mu_c$ & $T_c$ & $z_*$ & $\mathcal S_2(3)$ \\ 
\hline \hline
$-0.30$ & $3.084874$ & $0.029514$ & $0.930583$ & $-0.534027$ \\
\hline
$-0.10$ & $3.151255$ & $0.021279$ & $0.924788$ & $-0.513294$ \\
\hline
$ 0.00$ & $3.188094$ & $0.016633$ & $0.921381$ & $-0.499635$ \\
\hline
$ 0.05$ & $3.198193$ & $0.015350$ & $0.920424$ & $-0.498110$ \\
\hline
\end{tabular}
\end{table}

The negative sign
means that, at this order and with matched boundary sources, the droplet branch has
less strip entanglement than the normal state.
In other words, the strip has lower von Neumann entropy when the condensate is present, even though the temperature is the same. In a conventional superconductor, pairing leaves fewer low-energy electronic excitations available to carry entropy. The negative $\Delta S_A$ is consistent with such a reorganization of the low-energy degrees of freedom. The strip entropy alone cannot determine a number of Cooper pairs.  Increasing $\eta$ makes the
change slightly less negative.  The right plot fixes $\eta=0.025$ and compares $B=0,0.5,1$ at the same strip
width.  The newly computed coefficients are listed in Table~\ref{tab:onset-eta0025}.

\begin{table}[htbp]
\centering
\caption{Onset data for three magnetic fields at fixed $\eta=0.025$. The turning point $z_*$ and the entropy coefficient $\mathcal S_2(3)$ correspond to a strip of width $\ell=3$.}
\label{tab:onset-eta0025}
\begin{tabular}{@{}rrrrr@{}}
$B$ & $\mu_c$ & $T_c$ & $z_*$ & $\mathcal S_2(3)$ \\
\hline \hline
$0.0$ & $2.964903$ & $0.063848$ & $0.951157$ & $-0.743586$ \\
\hline
$0.5$ & $3.126527$ & $0.039288$ & $0.937038$ & $-0.567770$ \\
\hline
$1.0$ & $3.195346$ & $0.015712$ & $0.920695$ & $-0.497337$ \\
\hline
\end{tabular}
\end{table}

Thus the entropy deficit becomes less pronounced as the magnetic field
increases.  At $B=0$ the droplet Gaussian has the homogeneous limit
$e^{-|qB|x^2/2}\to1$,
whereas the nonzero-$B$ solutions retain the localized droplet conditions.
The straight temperature curves are the $O(\xi^2)$ prediction of
\eqref{eq:hee-temperature-map}. Noted that the values far below $T_c$ are a perturbative
extrapolation, rather than independent fully nonlinear low-temperature solutions.

\begin{figure}[t]
 \centering
 \includegraphics[width=0.96\textwidth]{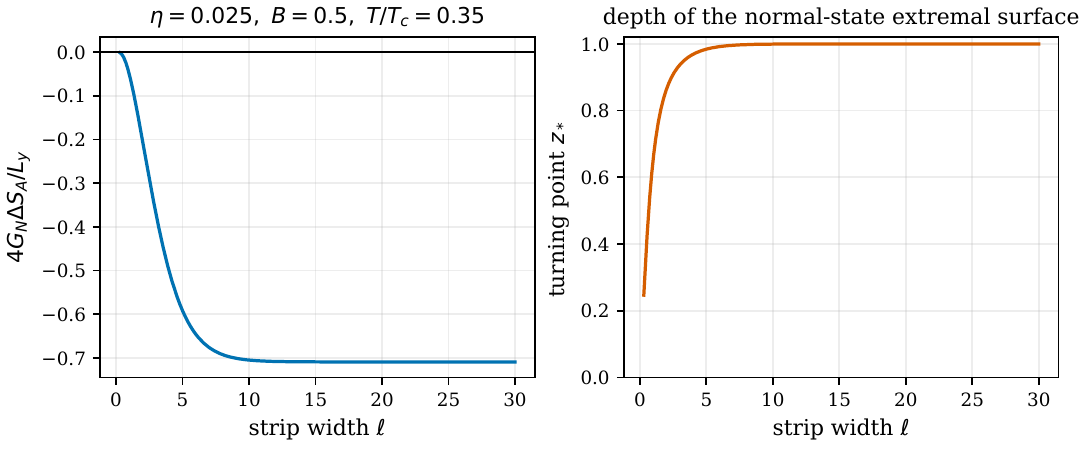}
 \caption{The strip-width dependence of the normalized entanglement entropy difference (left) and  the associated turning point (right) for $\eta=0.025$, $B=0.5$ and $T/T_c=0.35$.}
 \label{fig:hee-width}
\end{figure}

For the representative backreacted solution $\eta=0.025$, $B=0.5$ and
$T/T_c=0.35$, Fig.~\ref{fig:hee-width} displays the width dependence through
$\ell=30$.  
The magnitude initially grows as the surface crosses the localized response
near the droplet core and then saturates.  This plateau is expected because enlarging an
already wide strip adds surface area in a region where the perturbation has
decayed to zero, so the matched hairy--normal difference receives no further
extensive contribution.  At the same time $z_*$ approaches the horizon
exponentially, which requires a factorized blackening function and a
near-horizon adapted integration variable.

The geometric argument also has a simple interpretation in the boundary theory.
At finite temperature, the system can occupy a range of energy states, with lower-energy states generally more likely than higher-energy ones.
The uncertainty associated with which state is occupied gives rise to a thermal contribution to the strip entropy.
Once the strip extends well beyond the droplet, widening it adds a region with nearly the same thermal properties in both phases.
Both strip entropies can therefore continue to grow while their difference $\Delta S_A$ approaches a plateau.

\begin{figure}[t]
 \centering
 \includegraphics[width=0.96\textwidth]{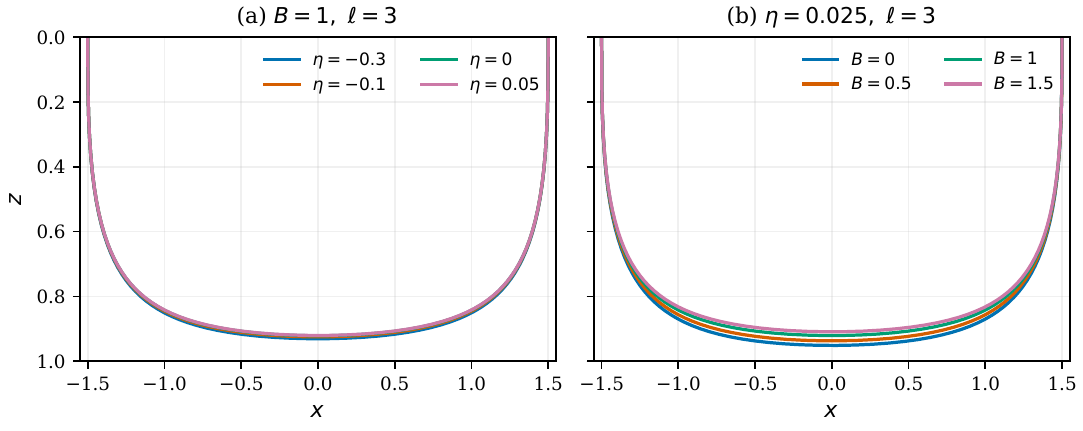}
 \caption{The normal-state extremal surfaces used in the second-order entropy
 calculation at $\ell=3$.  Panel (a) fixes $B=1$ and varies
 $\eta=-0.3,-0.1,0,0.05$, respectively, while panel (b) fixes $\eta=0.025$ and varies $B=0,0.5,1,1.5$, respectively. }
 \label{fig:hee-surfaces-eta}
\end{figure}

Fig.~\ref{fig:hee-surfaces-eta} gives both sets of normal-state extremal
surfaces on which \eqref{eq:hee-S2} is evaluated. Panel (a) varies $\eta$ at
$B=1$, while panel (b) varies $B$ at $\eta=0.025$.  They are also the
templates at $O(\xi^2)$ because the first embedding correction is not needed
for the entropy at this order.  The separations follow from the parameter
dependence of $(\mu_c,B)$ and hence of $h_0$.

\section{Conclusion and discussion}
\label{sec:discussion}

In this paper, we have studied the near-critical entanglement response of magnetically localized condensates in an Einstein--Maxwell--scalar model with a derivative coupling. The onset equation separates exactly, and the magnetic field fixes the lowest-Landau-level localization scale, whereas the scalar field parameter $\eta$ modifies the radial profile and condensation threshold. Within the parameter range examined, At fixed $\eta$, increasing the magnetic field generally lowers the critical temperature and suppresses the scalar instability, with the onset approaching extremality at $B=1.5$ near $\eta=0$. For small $B$, positive $\eta$ lowers $\mu_c$ and raises $T_c$, favoring condensation within the admissible parameter range. This range narrows as the magnetic field increases owing to the ellipticity constraint.

The localized scalar sources a stationary gravitational response, including radial--transverse and momentum components. 
We calculated the strip entanglement entropy correction at $O(\xi^2)$ order by evaluating the metric perturbation on the normal state extremal surface, in which case the first variation of the area due to the embedding vanishes for the fixed strip endpoint \cite{Mosk:2017vsz}. In the nonextremal examples, this correction is negative at matched boundary sources. For $\ell=3$, it becomes less negative as the coupling $\eta$ increases or as $B$ increases at fixed $\eta=0.025$. The representative width scan approaches a plateau, consistent with the entanglement entropy response concentrated around the condensate.
The condensate profile locates the superconducting order. The strip measurement shows how the entropy of a region changes as it comes to enclose that order.

We note that our studies on entanglement entropy apply near the onset of the localized branch. They do not establish a low-temperature continuation, dynamical stability, or thermodynamic preference over a vortex lattice. These results motivate applications to spatially inhomogeneous superconducting systems. Introducing appropriate boundary sources and condensate phases would extend the present framework to
superconductor–normal interfaces \cite{Kuang:2014kha} and Josephson junctions \cite{Horowitz:2011dz}. Varying the strip position and width could then probe how nonlocal correlations across the interface depend on the derivative coupling and magnetic field,
complementing local condensate and current observables. Allowing phase winding and dependence on both boundary spatial coordinates would also permit studies of vortex cores and Abrikosov lattices \cite{Donos:2020viz}, including the
sensitivity of entanglement to their spacing and arrangement.


\begin{thebibliography}{99}

\bibitem{Maldacena:1997re}
  J.~M.~Maldacena,
  ``The Large N limit of superconformal field theories and supergravity,"
  Int.\ J.\ Theor.\ Phys.\  {\bf 38}, 1113 (1999)
  [Adv.\ Theor.\ Math.\ Phys.\  {\bf 2}, 231 (1998)]
  [hep-th/9711200].

\bibitem{Gubser:1998bc}
  S.~S.~Gubser, I.~R.~Klebanov and A.~M.~Polyakov,
  ``Gauge theory correlators from noncritical string theory,"
  Phys.\ Lett.\ B {\bf 428}, 105 (1998)
  [hep-th/9802109].

\bibitem{Witten:1998qj}
  E.~Witten,
``Anti-de Sitter space and holography,"
  Adv.\ Theor.\ Math.\ Phys.\  {\bf 2}, 253 (1998)
  [hep-th/9802150].

\bibitem{Horowitz:2010gk}
  G.~T.~Horowitz,
 ``Introduction to Holographic Superconductors,"
  Lect.\ Notes Phys.\  {\bf 828}, 313 (2011)
  [arXiv:1002.1722 [hep-th]].

\bibitem{Hartnoll:2009sz}
  S.~A.~Hartnoll,
``Lectures on holographic methods for condensed matter physics,"
  Class.\ Quant.\ Grav.\  {\bf 26}, 224002 (2009)
  [arXiv:0903.3246 [hep-th]].

\bibitem{danielsson}
  U.H. Danielsson, E. Keski-Vakkuri and M. Kruczenski,
``Black hole formation in AdS and thermalization on the boundary,"
  JHEP {\bf02}, 039 (2000) [hep-th/9912209].


 \bibitem{janik1} R.A. Janik and R.B. Peschanski,
``Gauge/gravity duality and thermalization of a boost-invariant perfect fluid,"
 Phys. Rev. D {\bf74}, 046007 (2006) [hep-th/0606149].

 \bibitem{chesler}
 P.M. Chesler and L.G. Yaffe,
``Boost invariant flow, black hole formation and far-from-equilibrium dynamics in N = 4 supersymmetric Yang-Mills theory,"
 Phys. Rev. D {\bf82}, 026006 (2010) [arXiv:0906.4426[hep-th]].

\bibitem{garfinkle}
  D. Garfinkle, L.A.P. Zayas,
``Rapid Thermalization in Field Theory from Gravitational Collapse,"
  Phys. Rev. D {\bf84}, 066006 (2011) [arXiv:1106.2339[hep-th]].

\bibitem{Garfinkle:2011tc}
  D.~Garfinkle, L.~A.~Pando Zayas and D.~Reichmann,
 ``On Field Theory Thermalization from Gravitational
  Collapse",
  JHEP {\bf 1202}, 119 (2012)
  [arXiv:1110.5823 [hep-th]].



 \bibitem{bhattacharya}
 S. Bhattacharyya and S. Minwalla,
 ``Weak field black hole formation in asymptotically AdS spacetimes,"
 JHEP {\bf09}, 034 (2009) [arXiv:0904.0464 [hep-th]].


 \bibitem{lin}
 S. Lin and E. Shuryak,
``Toward the AdS/CFT gravity dual for high energy collisions. 3. Gravitationally collapsing shell and quasiequilibrium,"
 Phys. Rev. D {\bf78}, 125018 (2008) [arXiv:0808.0910 [hep-th]].


\bibitem{Balasubramanian:2010ce}
  V.~Balasubramanian, A.~Bernamonti, J.~de Boer, N.~Copland, B.~Craps, E.~Keski-Vakkuri, B.~Muller and A.~Schafer {\it et al.},
  "Thermalization of Strongly Coupled Field Theories,"
  Phys.\ Rev.\ Lett.\  {\bf 106}, 191601 (2011)
  [arXiv:1012.4753 [hep-th]].

\bibitem{Balasubramanian:2011ur}
  V.~Balasubramanian, A.~Bernamonti, J.~de Boer, N.~Copland, B.~Craps, E.~Keski-Vakkuri, B.~Muller and A.~Schafer {\it et al.},
``Holographic Thermalization,"
  Phys.\ Rev.\ D {\bf 84}, 026010 (2011)
  [arXiv:1103.2683 [hep-th]].

\bibitem{Hartnoll:2008vx}
S.~A.~Hartnoll, C.~P.~Herzog and G.~T.~Horowitz,
``Building a Holographic Superconductor,''
Phys. Rev. Lett. \textbf{101}, 031601 (2008)
[arXiv:0803.3295 [hep-th]].

\bibitem{Hartnoll:2008kx}
S.~A.~Hartnoll, C.~P.~Herzog and G.~T.~Horowitz,
``Holographic Superconductors,''
JHEP \textbf{12}, 015 (2008)
[arXiv:0810.1563 [hep-th]].

\bibitem{Gubser:2008px}
S.~S.~Gubser,
``Breaking an Abelian gauge symmetry near a black hole horizon,''
Phys. Rev. D \textbf{78} (2008), 065034
doi:10.1103/PhysRevD.78.065034
[arXiv:0801.2977 [hep-th]].

\bibitem{Alsup:2012ap}
J.~Alsup, E.~Papantonopoulos and G.~Siopsis,
``FFLO States in Holographic Superconductors,''
[arXiv:1208.4582 [hep-th]].

\bibitem{Alsup:2012kr}
J.~Alsup, E.~Papantonopoulos and G.~Siopsis,
``A Novel Mechanism to Generate FFLO States in Holographic Superconductors,''
Phys. Lett. B \textbf{720}, 379-384 (2013)
[arXiv:1210.1541 [hep-th]].

\bibitem{Ryu:2006bv}
S.~Ryu and T.~Takayanagi,
``Holographic derivation of entanglement entropy from AdS/CFT,''
Phys. Rev. Lett. \textbf{96}, 181602 (2006)
[arXiv:hep-th/0603001 [hep-th]].

\bibitem{Ryu:2006ef}
S.~Ryu and T.~Takayanagi,
``Aspects of Holographic Entanglement Entropy,''
JHEP \textbf{08}, 045 (2006)
[arXiv:hep-th/0605073 [hep-th]].

\bibitem{Albash:2012pd}
T.~Albash and C.~V.~Johnson,
``Holographic Studies of Entanglement Entropy in Superconductors,''
JHEP \textbf{05}, 079 (2012)
[arXiv:1202.2605 [hep-th]].

\bibitem{Nishioka:2009un}
T.~Nishioka, S.~Ryu and T.~Takayanagi,
``Holographic Entanglement Entropy: An Overview,''
J. Phys. A \textbf{42}, 504008 (2009)
[arXiv:0905.0932 [hep-th]].

\bibitem{Kuang:2014kha}
X.~M.~Kuang, E.~Papantonopoulos and B.~Wang,
``Entanglement Entropy as a Probe of the Proximity Effect in Holographic Superconductors,''
JHEP \textbf{05}, 130 (2014)
[arXiv:1401.5720 [hep-th]].

\bibitem{Kuang:2013oqa}
X.~M.~Kuang, E.~Papantonopoulos, G.~Siopsis and B.~Wang,
``Building a Holographic Superconductor with Higher-derivative Couplings,''
Phys. Rev. D \textbf{88}, 086008 (2013)
[arXiv:1303.2575 [hep-th]].

\bibitem{Albash:2009iq}
T.~Albash and C.~V.~Johnson,
``Vortex and Droplet Engineering in Holographic Superconductors,''
Phys. Rev. D \textbf{80} (2009), 126009
[arXiv:0906.1795 [hep-th]].

\bibitem{Klebanov:1999tb}
I.~R.~Klebanov and E.~Witten,
``AdS / CFT correspondence and symmetry breaking,''
Nucl. Phys. B \textbf{556} (1999), 89-114
[arXiv:hep-th/9905104 [hep-th]].


\bibitem{Nakano:2008xc}
E.~Nakano and W.~Y.~Wen,
``Critical magnetic field in a holographic superconductor,''
Phys. Rev. D \textbf{78} (2008), 046004
[arXiv:0804.3180 [hep-th]].



\bibitem{Albash:2008eh}
T.~Albash and C.~V.~Johnson,
``A Holographic Superconductor in an External Magnetic Field,''
JHEP \textbf{09} (2008), 121
[arXiv:0804.3466 [hep-th]].

\bibitem{Skenderis:2002wp}
K.~Skenderis,
``Lecture notes on holographic renormalization,''
Class. Quant. Grav. \textbf{19} (2002), 5849-5876
[arXiv:hep-th/0209067 [hep-th]].

\bibitem{Hubeny:2007xt}
V.~E.~Hubeny, M.~Rangamani and T.~Takayanagi,
``A Covariant holographic entanglement entropy proposal,''
JHEP \textbf{07}, 062 (2007)
[arXiv:0705.0016 [hep-th]].

\bibitem{Mosk:2017vsz}
B.~Mosk,
``Metric perturbations of extremal surfaces,''
Class. Quant. Grav. \textbf{35}, no.4, 045013 (2018)
[arXiv:1710.01316 [hep-th]].

\bibitem{Horowitz:2011dz}
G.~T.~Horowitz, J.~E.~Santos and B.~Way,
``A Holographic Josephson Junction,''
Phys. Rev. Lett. \textbf{106}, 221601 (2011)
[arXiv:1101.3326 [hep-th]].


\bibitem{Donos:2020viz}
A.~Donos, J.~P.~Gauntlett and C.~Pantelidou,
``Holographic Abrikosov Lattices,''
JHEP \textbf{07}, 095 (2020)
[arXiv:2001.11510 [hep-th]].

\end{thebibliography}

\end{document}